\documentclass[conference]{IEEEtran}
\usepackage{cite}
\usepackage{amsmath,amssymb,amsfonts}
\usepackage{algorithmic}
\usepackage{graphicx}
\usepackage{textcomp}
\usepackage{xcolor}
\usepackage{listings}
\usepackage{booktabs}
\usepackage[most]{tcolorbox}

\definecolor{impHigh}{HTML}{C00000}  
\definecolor{impMed}{HTML}{E67E22}   
\definecolor{impLow}{HTML}{2E86C1}   
\definecolor{impNote}{HTML}{555555}  

\def\BibTeX{{\rm B\kern-.05em{\sc i\kern-.025em b}\kern-.08em
    T\kern-.1667em\lower.7ex\hbox{E}\kern-.125emX}}
\begin{document}

\title{Exploring the Performance of Lightweight LLMs for Portfolio Optimization}

\author{
\IEEEauthorblockN{Deddy Jobson}
\IEEEauthorblockA{\textit{Institute of Systems and Information Engineering} \\
\textit{University of Tsukuba}\\
Tsukuba, Japan \\
s2360200@s.tsukuba.ac.jp}
\and
\IEEEauthorblockN{Yuichi Takano}
\IEEEauthorblockA{\textit{Institute of Systems and Information Engineering} \\
\textit{University of Tsukuba}\\
Tsukuba, Japan \\
ytakano@sk.tsukuba.ac.jp}
}

\maketitle

\begin{abstract}
We investigate the performance of Small Language Models (SLMs) (lightweight LLMs with less than 10B parameters) on the task of portfolio optimization to assess their feasibility for financial tasks that require on-prem deployment of models to ensure the security of sensitive data. We explore a number of SLM providers and sizes to compare the relative performance within SLMs. We find that SLMs can outperform a number of standard methods like Markowitz mean-variance optimization for small-scale problems with few assets, while performing comparably to state-of-the-art methods like Wasserstein Distributionally Robust Optimization (DRO) for scenarios with larger number of assets. We deep dive into the SLM's decision making using prompt ablation sensitivity maps to explain how SLMs perform portfolio optimization. We release our codebase on GitHub to invite others to replicate and extend our work.
\end{abstract}


\section{Introduction}

Small Language Models (SLMs) based on the transformer architecture have revolutionized the field of Natural Language Processing (NLP) and have become the state of the art for a variety of NLP tasks. However, their impact is not restricted to the field of NLP. Ever since the success of language model architectures to the problem of image classification\cite{dosovitskiy_image_2021}, there has been considerable interest in the extent to which they excel in other modalities like audio, graphs, etc.\cite{borsos_audiolm_2023,brohan_rt-2_2023}. Furthermore, experiments have also shown that SLMs can be used as zero shot recommender systems\cite{hou_large_2024} and give state of the art performance. 

We are especially interested in the ability of SLMs to reason mathematically, since that is crucial for financial decision making. Earlier SLMs had struggles solving mathematical problems \cite{hendrycks_measuring_2021}. While SLMs have no issues with smaller numbers, larger numbers are harder for them to reason with. With newer prompting methods such as chain of thought prompting that teach SLMs to divide and conquer problems, they have shown to be able to improve their performance on that front too\cite{wei_chain--thought_2022}. More recently, SLMs have shown to be capable of making expert-level financial decisions in portfolio optimization problems\cite{pelster_can_2024,wu_bloomberggpt_2023}. 

While larger language models with tool usage are able to perform considerable feats, smaller language models have not been tested as thoroughly for portfolio optimization, to the best of our knowledge. While these models are less capable than their larger counterparts (as per scaling laws\cite{lee_large_2025}), they come with other benefits in the form of 
\begin{itemize}
    \item Data privacy: financial data typically requires much higher security standards, which may require data to be stored in house
    \item Ease of deployment: unlike larger language models which require GPU clusters, smaller models can be deployed with smaller GPUs or even CPUs in some cases 
\end{itemize}
Of the above, the former attribute, privacy, is an underexplored problem, as per a recent survey by Lee et al.\cite{lee_large_2025}.
In this paper, we focus on the ability of smaller language models in the task of portfolio optimization.
Our contributions are as follows. 
\begin{itemize}
    \item We propose the usage of locally served SLMs for portfolio optimization.
    \item We show how such SLMs can be used with log-returns matrices to generate recommendations for future portfolios.
    \item We conduct experiments with various SLMs from a number of providers and at a number of sizes, comparing with traditional and SOTA baselines. 
    \item We release our codebase with scripts to automatically download publicly available datasets and conduct experiments. 
\end{itemize}

\section{Background and Related Work}
Most studies on Small Language Models in finance focus on the role of State Of The Art (SOTA) language models, as detailed by Dong et al.\cite{dong_large_2025} and Li et al.\cite{li_large_2023}. While there is value in knowing the limits of the capabilities of today's frontier models, such studies are blind to practical considerations that limit the adoption of such models in the industry\cite{lee_large_2025}. Even so, the ideas from research applying frontier models on portfolio are of good reference.

A considerable amount of research primarily focuses on ChatGPT's ability to make financial decisions. Romanko et al.\cite{romanko_chatgpt-based_2023} investigate GPT-4's ability to perform stock selection from the S\&P 500 index, finding it to perform well at stock selection. Ko and Lee\cite{ko_can_2024} show that ChatGPT can curate financial portfolios that outperform random asset selections. On the other hand, Xie et al.\cite{xie_wall_2023} find the prediction ability of ChatGPT to be subpar to a number of traditional baselines. Against these mixed results, our study empirically evaluates smaller SLMs for the same problem. 

\section{Problem Statement}

We formally define the portfolio optimization problem. Consider $n$ number of assets we can split our weights at time step $t\in\{1,2,\dots,T\}$ $\mathbf{w_t} \in \mathbb{R}^n$ in, such that ${\mathbf{w_t} : \mathbf{1}^\top \mathbf{w_t} = 1, \mathbf{w_t} \ge 0}$ element-wise.

We have historical returns up to $m$ time periods in the past.
$${\mathbf{r}_{t-m+1}, \dots, \mathbf{r}_t}, \quad \mathbf{r}_\tau \in \mathbb{R}^n$$ We compute log-returns $\mathbf{r}_t=\log(\mathbf{x}_t)$ for model inputs, but simulate portfolio wealth multiplicatively using the price relatives $\mathbf{x}_t$.

Our goal is to choose the best value for $\mathbf{w_t}$ at each time step $t$ to maximize the total value of our portfolio $V_{t+1}$. Considering the price relatives to be $\mathbf{x}_t \in \mathbb{R}^n_{>0}$,
$$V_{t+1} = \, (\mathbf{w}_t^\top \mathbf{x}_t)\, \bigl(1 - c\,\lVert \mathbf{w}_t - \mathbf{w}_{t-1}\rVert_1 \bigr) V_t,
  \quad V_0 = 1$$
$c$ is the transaction cost, which we set to 0.1\% per turnover in our experiments. Furthermore, we set $m$ to 10, so at each step, we take in the last 10 time periods. 

\section{Methods}
\subsection{Operations Research}
Operations Research (OR) considers the portfolio optimization problem to be that of a static or semi-static mathematical programming problem. Here, we primarily consider the Markowitz mean-variance strategy as a key method, as done by a number of prior studies \cite{evstigneev_mean-variance_2015,uehara_robust_2024}. While we focus on standard formulations, the field has evolved to include multi-period selection using kernel-based policies \cite{takano_multi-period_2014} to handle dimensionality more effectively. The Markowitz mean-variance method boils down to using an estimate of the mean and variance of returns to decide the best reweighting approach. 
\begin{align}
\hat{\boldsymbol{\mu}}_t &= \frac{1}{m} \sum_{i=0}^{m-1} \mathbf{r}_{t-i} \\
\hat{\boldsymbol{\Sigma}}_t &= \frac{1}{m-1}
\sum_{i=0}^{m-1}
(\mathbf{r}_{t-i} - \hat{\boldsymbol{\mu}}_t)
(\mathbf{r}_{t-i} - \hat{\boldsymbol{\mu}}_t)^\top
\end{align}
We then solve the following optimization problem to get the new weights. 
\begin{align}
  \max_{\mathbf{w}_t \in \mathcal{W}} \quad
  \mathbf{w}_t^\top \hat{\boldsymbol{\mu}}_t
  - \lambda \mathbf{w}_t^\top \hat{\boldsymbol{\Sigma}}_t \mathbf{w}_t
\end{align}
We use a ridge-regularized covariance, ($\hat{\boldsymbol{\Sigma}}_t \leftarrow \hat{\boldsymbol{\Sigma}}_t + \gamma I$) with $\gamma = 10^{-6}$, to ensure invertibility when ($m < n$).

We additionally consider the Conditional Value-at-Risk (CVaR) method\cite{hodge_optimization_2000,takano_dynamic_2023} and Hierarchical Risk Parity methods (HRP)\cite{antonov_overcoming_2024}. The CVaR method solves an optimization problem to minimize the reoccurrence of the worst-case scenario (with confidence level $\alpha=0.95$). The HRP method attempts to diversify portfolios after clustering assets using a distance metric defined by $\sqrt{0.5(1-\rho)}$, where $\rho$ is the Pearson correlation between asset return series. 

We finally consider the Wasserstein-based distributionally robust optimization (DRO)\cite{wu_distributionally_2023} method as it is one of the state of the art methods. Recent advancements in this area have also incorporated cardinality constraints into the DRO framework \cite{kobayashi_cardinality-constrained_2023} to enhance practical applicability. This method takes into account a certain amount of risk of investment, captured in the form of uncertainty sets. 

\subsection{Small Language Models}

Finally, we get to our SLM approaches. Our approach relies on various prompting strategies applied to local SLMs. The novelty in our approach is the direct passing of matrices to SLMs. SLMs have been shown to be considerably good across modalities they have not been explicitly trained for; for example, SLMs trained purely on textual data has been shown to perform well at image classification\cite{gu_i_2023}. The model we choose is the 1.7 billion parameter variant of Qwen 3, selected after benchmarking five SLM providers on the DJIA dataset. We set temperature=0 to minimize variability.

As for prompting strategies, we consider the following approaches: 
\subsubsection{One Shot Prompting}
Our simplest method involves telling the SLM the number of assets and lookback period. We then pass the matrix of log returns of all assets over the lookback period. Below is the exact prompt we used. We use log returns as our design choice since portfolio growth is multiplicative in prices. Outputs are parsed from JSON and projected to a simplex (refer Implementation Details). Below is our prompt template.

\begin{lstlisting}
You are a portfolio allocation model. Output portfolio weights for exactly {n_assets} assets.

Input: Log-returns matrix with {lookback} periods and {n_assets} assets.
Output: JSON object with exactly {n_assets} weights: {{"weights": [w1, w2, ..., w{n_assets}]}}
Constraints: All weights >= 0, weights sum to 1.

Data: {data}

Output:
\end{lstlisting}

\subsubsection{Few Shot Prompting}
We next try an In Context Learning (ICL) approach\cite{brown_language_2020}. By giving structured examples to the Small Language Model, teaching it patterns to make financial decisions, we guide the SLM's output structure and logic. Below is the prompt we use. 

\begin{lstlisting}
You are a portfolio allocation model. Output portfolio weights for exactly {n_assets} assets.
Constraints: weights >= 0, weights sum to 1.
Output JSON only: {{"weights": [w1, w2, ..., w{n_assets}]}}

Example 1 (3 assets):
Input: [[0.02, 0.01, -0.01], [0.03, 0.00, -0.02], [0.01, 0.02, -0.01]]
Output: {{"weights": [0.67, 0.33, 0.00]}}

Example 2 (4 assets):
Input: [[0.0032, 0.0112, 0.0177, 0.0060],[0.0107, 0.0125, 0.0195, -0.0022],[0.0066, 0.0140, 0.0078, 0.0116],[0.0019, 0.0071, 0.0104, 0.0196]]
Output: {"weights": [0.1664, 0.4364, 0.2863, 0.1109]}

Now solve ({n_assets} assets):
Input: {data}
Output:
\end{lstlisting}

The numbers in the above prompt were not chosen arbitrarily. We use heuristics to decide that the assets performing well should get more investment at the expense of those performing bad. The SLM can therefore learn from these examples to make more sound choices.
The numbers in the above prompt were not chosen arbitrarily. They were generated using a simple Sharpe-like heuristic: for each asset, we compute the sample mean return divided by sample volatility, clip negative scores to zero, and normalize the remaining scores to sum to one. 
Therefore, the few-shot examples manually inject a risk-adjusted momentum rule rather than leaving the SLM to decide from scratch. 

\subsubsection{Chain of Thought Prompting}
Lastly, we consider chain of thought prompting method. While this method has become obsolete with the advent of reasoning models, there is still value in applying it to smaller language models. Below is the prompt we use.

\begin{lstlisting}
You are a portfolio allocation model. Output weights for exactly {n_assets} assets.

Steps:
1. There are {n_assets} assets and {lookback} periods of data
2. Calculate mean return for each asset
3. Assess volatility of each asset
4. Allocate weights considering risk-return tradeoff

Data: {data}
Output: {{"weights": [w1, w2, ..., w{n_assets}]}}
\end{lstlisting}

\section{Data}

We use the following public datasets used by a number of other papers for online portfolio selection\cite{li_online_2014}, as shown in Table \ref{tab:datasets}:
\begin{itemize}
    \item New York Stock Exchange (NYSE)
    \item Dow Jones Industrial Average (DJIA)
    \item Standard \& Poor’s 500 (SP500)
    \item Morgan Stanley Capital International (MSCI)
\end{itemize}

We use NYSE for our deep dives since it is our largest dataset, though we compare our approaches over all the datasets. 

\begin{table}[h]
\centering
\begin{tabular}{lcc}
\hline
\textbf{Dataset} & \textbf{$T$} & \textbf{$n$} \\
\hline
New York Stock Exchange (NYSE)     & 5651 & 36 \\
Dow Jones Industrial Average (DJIA) & 507  & 30 \\
Standard \& Poor’s 500 (SP500)     & 1276 & 25 \\
Morgan Stanley Capital International (MSCI)     & 1043 & 24 \\
\hline
\end{tabular}
\caption{Experiment datasets used, with number of assets $n$ and time periods $T$.}
\label{tab:datasets}
\end{table}

To analyze the performance of SLMs on smaller-scale problems, we work with reduced-dimension datasets which consider a subset of assets from the above datasets. 

\section{Implementation Details}
We implement our benchmark using Ollama to host SLMs locally. We used structured outputs to force the output of the SLM to make a JSON string. This ensures the output generated by the SLM is usable in downstream applications. Furthermore, we applied processing steps to clip negative numbers to zero and normalize the weights generated by the SLM so that their sum will always be one. 
Our full codebase including code for benchmarks and prompt-ablation studies can be found on GitHub.\footnote{https://github.com/deddyjobson/llm-portfolio-optimization}

\section{Experimental Setup}
Our primary goal is to assess the performance of SLMs for portfolio optimization, compared to other baseline methods. 
Since the SLM methods and OR methods do not require any training, we run them on the whole dataset without shuffling. 

We track a number of metrics in our experiments.
\subsection{Net Returns (percent)}
The simplest objective is to maximize returns.
\begin{align}
    \mathrm{TotalReturn} = 100\left(\frac{V_T}{V_0} - 1\right)    
\end{align}

\subsection{Sharpe Ratio}
The Sharpe ratio is used as a risk-normalized way of measuring gains. Our definition of the sharpe ratio will use a zero risk-free rate. This will be our primary metric in our experiments. 

\begin{align}
    \mathrm{Sharpe Ratio} = \frac{\overline{r}}{\sigma(r)}\sqrt{D}
\end{align}
$r$ is our returns. $\overline{r}$ and $\sigma(r)$ are the mean and standard deviation of the daily returns.
$D$ is the number of trading days per year used for annualization. We set it to 252 for our experiments. 

\subsection{Turnover}
We also track the turnover, the rate at which the portfolio gets changed. This gives a sense of the expected transaction cost/commission fee. Note that the turnover can exceed 100\% if there is considerable rebalancing.
\begin{align}
  \mathrm{AvgTurnover} = 100 \cdot \frac{1}{T}\sum_{t=1}^{T} \sum_{i=1}^n \left|w_{t,i} - w_{t-1,i}\right|
\end{align}

\section{Results} 

In table \ref{tab:nyse_scale_5-no-dac}, we compare the performance of all our methods in the Methods section on a subset of the NYSE dataset containing the first five assets in the dataset. For this 5-asset case, we find that the few shot method of SLMs achieves the highest Sharpe ratio, followed by the Wasserstein DRO method.

Looking at the performance over the full dataset however, we see that the performance of SLMs regresses to that of the buy-and-hold strategy with a turnover close to zero. While still being the best performing model, contrasting with the high turnover in the 5-asset case (~30\%), the SLMs seem to hit capacity limits in large-N settings. 

\begin{table}[h]
\centering
\caption{NYSE (5 assets) results}
\label{tab:nyse_scale_5-no-dac}
\begin{tabular}{lrrr}
\toprule
Method & Total Return (\%) & Sharpe & Avg Turnover (\%) \\
\midrule
MeanVariance & 6.67 & 2.941 & 44.92 \\
CVaR & 4.66 & 4.428 & 36.27 \\
HRP & 4.28 & 3.849 & 26.42 \\
Wasserstein-DRO & 7.89 & 6.778 & 0.00 \\
SLM-Direct & 7.27 & 6.332 & 37.53 \\
SLM-FewShot & 11.47 & 7.026 & 44.45 \\
SLM-CoT & 6.87 & 5.972 & 32.81 \\
\bottomrule
\end{tabular}
\end{table}

\begin{table}[h]
  \centering
  \caption{NYSE (all assets) results}
  \label{tab:nyse_full-combined}
  \begin{tabular}{lrrr}
    \toprule
    Method & Total Return (\%) & Sharpe & Avg Turnover (\%) \\
    \midrule
    MeanVariance & $-$81.03 & $-$1.179 & 84.94 \\
    CVaR & $-$50.75 & $-$0.718 & 72.98 \\
    HRP & 37.26 & 0.566 & 53.95 \\
    Wasserstein-DRO & 95.15 & 1.100 & 3.68 \\
    SLM-Direct & 117.35 & 1.268 & 0.04 \\
    SLM-FewShot & 117.42 & 1.269 & 0.09 \\
    SLM-CoT & 112.01 & 1.231 & 2.10 \\
    \bottomrule
  \end{tabular}
\end{table}

We next look at just the sharpe ratios across our full datasets (all assets), based on Sharpe ratio (Table \ref{tab:sharpe-by-method}). We then rank each strategy and compute the average rank of each method across all datasets. We see that SLM methods generally outperform the traditional OR baselines (MeanVariance, CVaR, HRP), while the Wasserstein DRO method achieves the best average rank overall.

\begin{table}[h]
  \centering
  \caption{Sharpe ratios by method and dataset (full) with recomputed average rank (higher Sharpe = better)}
  \label{tab:sharpe-by-method}
  \begin{tabular}{lrrrrr}
    \toprule
    Method & NYSE & DJIA & MSCI & SP500 & Avg. Rank \\
    \midrule
    MeanVariance       & -1.18 & -1.54 & -2.35 & -1.95 & 6.50 \\
    CVaR               & -0.72 & -2.82 & -0.33 & -2.75 & 6.50 \\
    HRP                & 0.56 & -0.91 & 1.20 & -1.29 & 4.50 \\
    Wasserstein-DRO    & 1.10 & 0.62 & 1.49 & -0.53 & 2.00 \\
    SLM-Direct         & 1.27 & 0.77 & 0.56 & -1.06 & 2.50 \\
    SLM-FewShot        & 1.27 & 0.46 & 0.43 & -0.71 & 3.00 \\
    SLM-CoT            & 1.23 & 0.43 & 1.47 & -0.59 & 2.75 \\
    \bottomrule
  \end{tabular}
\end{table}

\subsection{Failure Modes}
We investigate failure modes of SLMs which especially crop up when working with larger datasets with more assets.
\subsubsection{Parse Errors}
In our earlier iterations of our experiments, SLMs sometimes (~10\%) failed to generate valid portfolios since our instructions were incomplete. Adding details such as the number of assets we are working with, and improving the format of the structured output to take in precisely a JSON of an array of numbers helped reduce the parse rate to zero. 

\subsubsection{Regression to buy-and-hold}
We see that when working with larger datasets with more assets, SLMs revert to a "buy-and-hold strategy", as evinced by the low turnover in Table \ref{tab:nyse_full-combined} compared to Table \ref{tab:nyse_scale_5-no-dac}, wherein they stick to the same portfolio. While the buy-and-hold strategy seems to have paid off in these scenarios, similar to what was found by DeMiguel et al.\cite{demiguel_optimal_2009}, it is important to investigate whether SLMs can outperform OR methods in scenarios where such strategies are known to not work well\cite{chen_optimal_2022}. 
Note that with the five asset dataset, the SLM deviates considerably from such a strategy, as evinced by the large turnover. A future research avenue will be to extend the advantages in the 5-asset study to larger scenarios.
Possible causes of this regression toward buy-and-hold include context-window limitations, reduced numerical precision at scale, etc. Overcoming these issues could unlock applications to more complex portfolios and represents a promising direction for future research.

\subsection{Ablation Sensitivity Map}
To analyze how SLMs make decisions for portfolio optimization, we perform an ablation study of the prompt to generate an ablation map at the word level. We iterate over words (space separated), removing and restoring them one at a time and measuring the absolute change in sharpe ratio. We normalized the magnitude of the changes, keeping them between zero and one, and then color code them at grey $<$ blue $<$ yellow $<$ orange. Keeping the page limit in mind, we only look at the performance of the few shot version's prompt, since it is our best performing approach.

\begin{figure}[!t]
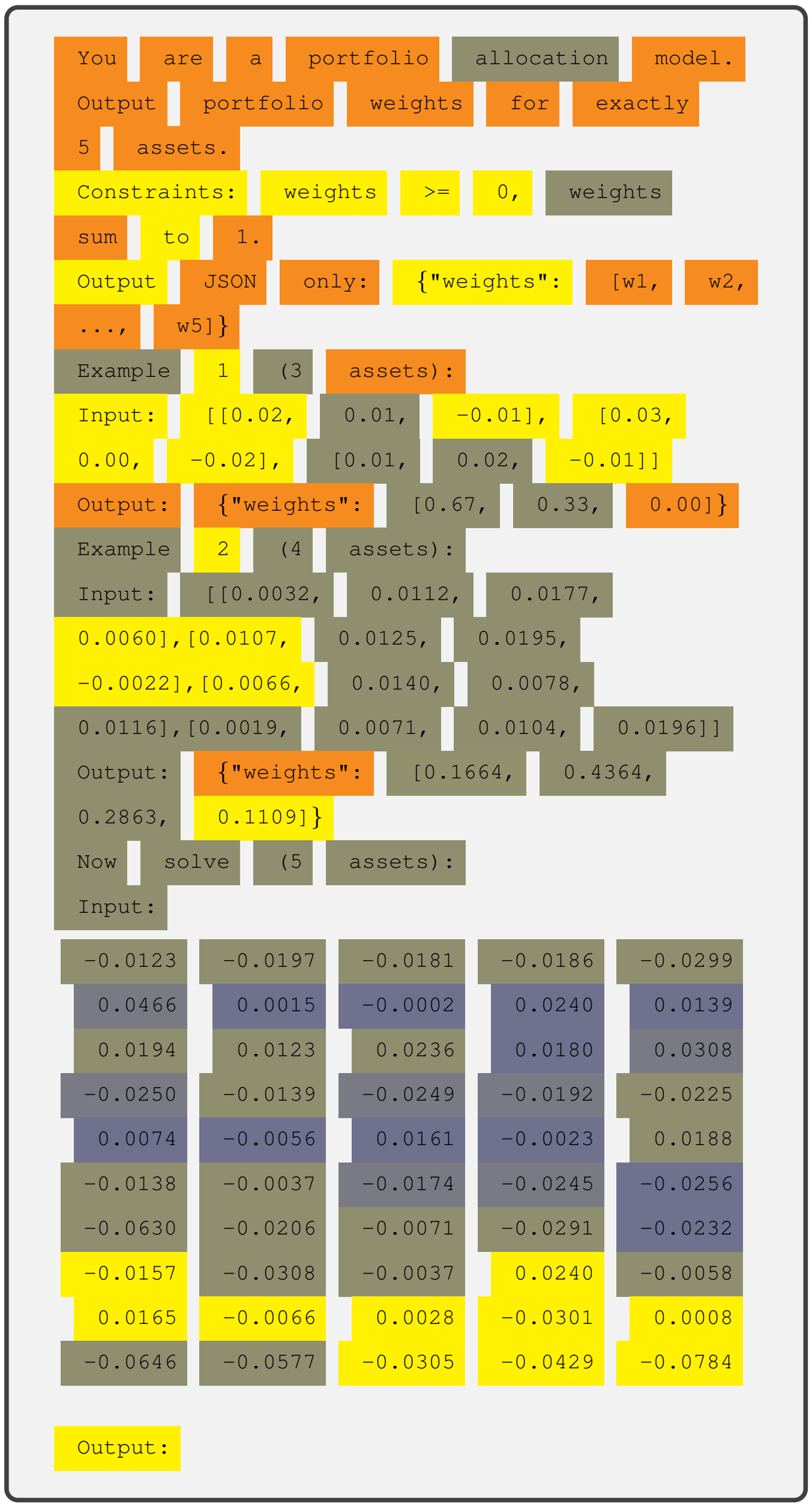

\centering 
\begin{tcolorbox}

\begin{flushleft}
{\ttfamily\scriptsize\obeyspaces\obeylines
\colorbox{yellow!46!red}{\strut You} \colorbox{yellow!46!red}{\strut are} \colorbox{yellow!46!red}{\strut a} \colorbox{yellow!46!red}{\strut portfolio} \colorbox{blue!44!yellow}{\strut allocation} \colorbox{yellow!46!red}{\strut model.} \colorbox{yellow!46!red}{\strut Output} \colorbox{yellow!46!red}{\strut portfolio} \colorbox{yellow!46!red}{\strut weights} \colorbox{yellow!46!red}{\strut for} \colorbox{yellow!46!red}{\strut exactly} \colorbox{yellow!46!red}{\strut 5} \colorbox{yellow!46!red}{\strut assets.}
\colorbox{blue!0!yellow}{\strut Constraints:} \colorbox{blue!0!yellow}{\strut weights} \colorbox{blue!0!yellow}{\strut >=} \colorbox{blue!0!yellow}{\strut 0,} \colorbox{blue!44!yellow}{\strut weights} \colorbox{yellow!46!red}{\strut sum} \colorbox{blue!0!yellow}{\strut to} \colorbox{yellow!46!red}{\strut 1.}
\colorbox{blue!0!yellow}{\strut Output} \colorbox{yellow!46!red}{\strut JSON} \colorbox{yellow!46!red}{\strut only:} \colorbox{blue!0!yellow}{\strut \{"weights":} \colorbox{yellow!46!red}{\strut [w1,} \colorbox{yellow!46!red}{\strut w2,} \colorbox{yellow!46!red}{\strut ...,} \colorbox{yellow!46!red}{\strut w5]\}}
\colorbox{blue!44!yellow}{\strut Example} \colorbox{blue!0!yellow}{\strut 1} \colorbox{blue!44!yellow}{\strut (3} \colorbox{yellow!46!red}{\strut assets):}
\colorbox{blue!0!yellow}{\strut Input:} \colorbox{blue!0!yellow}{\strut [[0.02,} \colorbox{blue!44!yellow}{\strut 0.01,} \colorbox{blue!0!yellow}{\strut -0.01],} \colorbox{blue!0!yellow}{\strut [0.03,} \colorbox{blue!0!yellow}{\strut 0.00,} \colorbox{blue!0!yellow}{\strut -0.02],} \colorbox{blue!44!yellow}{\strut [0.01,} \colorbox{blue!44!yellow}{\strut 0.02,} \colorbox{blue!0!yellow}{\strut -0.01]]}
\colorbox{yellow!46!red}{\strut Output:} \colorbox{yellow!46!red}{\strut \{"weights":} \colorbox{blue!44!yellow}{\strut [0.67,} \colorbox{blue!44!yellow}{\strut 0.33,} \colorbox{yellow!46!red}{\strut 0.00]\}}
\colorbox{blue!44!yellow}{\strut Example} \colorbox{blue!0!yellow}{\strut 2} \colorbox{blue!44!yellow}{\strut (4} \colorbox{blue!44!yellow}{\strut assets):}
\colorbox{blue!44!yellow}{\strut Input:} \colorbox{blue!44!yellow}{\strut [[0.0032,} \colorbox{blue!44!yellow}{\strut 0.0112,} \colorbox{blue!44!yellow}{\strut 0.0177,} \colorbox{blue!0!yellow}{\strut 0.0060],[0.0107,} \colorbox{blue!44!yellow}{\strut 0.0125,} \colorbox{blue!44!yellow}{\strut 0.0195,} \colorbox{blue!0!yellow}{\strut -0.0022],[0.0066,} \colorbox{blue!44!yellow}{\strut 0.0140,} \colorbox{blue!44!yellow}{\strut 0.0078,} \colorbox{blue!44!yellow}{\strut 0.0116],[0.0019,} \colorbox{blue!44!yellow}{\strut 0.0071,} \colorbox{blue!44!yellow}{\strut 0.0104,} \colorbox{blue!44!yellow}{\strut 0.0196]]}
\colorbox{blue!44!yellow}{\strut Output:} \colorbox{yellow!46!red}{\strut \{"weights":} \colorbox{blue!43!yellow}{\strut [0.1664,} \colorbox{blue!44!yellow}{\strut 0.4364,} \colorbox{blue!44!yellow}{\strut 0.2863,} \colorbox{yellow!100!red}{\strut 0.1109]\}}
\colorbox{blue!44!yellow}{\strut Now} \colorbox{blue!44!yellow}{\strut solve} \colorbox{blue!44!yellow}{\strut (5} \colorbox{blue!44!yellow}{\strut assets):}
\colorbox{blue!44!yellow}{\strut Input:} \par\smallskip
\renewcommand{\arraystretch}{1.2}
\setlength{\tabcolsep}{2pt}
\begin{tabular}{rrrrr}
\colorbox{blue!44!yellow}{\strut -0.0123} & \colorbox{blue!44!yellow}{\strut -0.0197} & \colorbox{blue!44!yellow}{\strut -0.0181} & \colorbox{blue!44!yellow}{\strut -0.0186} & \colorbox{blue!44!yellow}{\strut -0.0299} \\
\colorbox{blue!52!yellow}{\strut 0.0466} & \colorbox{blue!56!yellow}{\strut 0.0015} & \colorbox{blue!56!yellow}{\strut -0.0002} & \colorbox{blue!56!yellow}{\strut 0.0240} & \colorbox{blue!56!yellow}{\strut 0.0139} \\
\colorbox{blue!44!yellow}{\strut 0.0194} & \colorbox{blue!44!yellow}{\strut 0.0123} & \colorbox{blue!44!yellow}{\strut 0.0236} & \colorbox{blue!56!yellow}{\strut 0.0180} & \colorbox{blue!52!yellow}{\strut 0.0308} \\
\colorbox{blue!52!yellow}{\strut -0.0250} & \colorbox{blue!44!yellow}{\strut -0.0139} & \colorbox{blue!52!yellow}{\strut -0.0249} & \colorbox{blue!52!yellow}{\strut -0.0192} & \colorbox{blue!44!yellow}{\strut -0.0225} \\
\colorbox{blue!56!yellow}{\strut 0.0074} & \colorbox{blue!56!yellow}{\strut -0.0056} & \colorbox{blue!56!yellow}{\strut 0.0161} & \colorbox{blue!56!yellow}{\strut -0.0023} & \colorbox{blue!44!yellow}{\strut 0.0188} \\
\colorbox{blue!44!yellow}{\strut -0.0138} & \colorbox{blue!44!yellow}{\strut -0.0037} & \colorbox{blue!52!yellow}{\strut -0.0174} & \colorbox{blue!52!yellow}{\strut -0.0245} & \colorbox{blue!56!yellow}{\strut -0.0256} \\
\colorbox{blue!44!yellow}{\strut -0.0630} & \colorbox{blue!44!yellow}{\strut -0.0206} & \colorbox{blue!44!yellow}{\strut -0.0071} & \colorbox{blue!44!yellow}{\strut -0.0291} & \colorbox{blue!56!yellow}{\strut -0.0232} \\
\colorbox{blue!0!yellow}{\strut -0.0157} & \colorbox{blue!44!yellow}{\strut -0.0308} & \colorbox{blue!44!yellow}{\strut -0.0037} & \colorbox{blue!0!yellow}{\strut 0.0240} & \colorbox{blue!44!yellow}{\strut -0.0058} \\
\colorbox{blue!0!yellow}{\strut 0.0165} & \colorbox{blue!0!yellow}{\strut -0.0066} & \colorbox{blue!0!yellow}{\strut 0.0028} & \colorbox{blue!0!yellow}{\strut -0.0301} & \colorbox{blue!0!yellow}{\strut 0.0008} \\
\colorbox{blue!44!yellow}{\strut -0.0646} & \colorbox{blue!44!yellow}{\strut -0.0577} & \colorbox{blue!0!yellow}{\strut -0.0305} & \colorbox{blue!0!yellow}{\strut -0.0429} & \colorbox{blue!0!yellow}{\strut -0.0784} \\
\end{tabular}
\par\smallskip
\colorbox{blue!0!yellow}{\strut Output:}
}
\end{flushleft}
\end{tcolorbox}

\caption{Ablation map of our few shot portfolio optimizer: We remove each word in turn and measure the change in sharpe ratio. We see that the SLM focuses most on the role and the expected output format. Within the input, it only focuses on the most recent set of returns.}
\label{fig:ablation_fewshot}

\end{figure}

As can be seen in Figure \ref{fig:ablation_fewshot}, we note that the SLM had most attention on the role it was to play, and output requirements. Within the input weight matrix, it seems that attention is primarily given to the bottom of the matrix i.e. the most recent data points. This is in contrast with traditional portfolio optimization algorithms which consider all the data at their disposal. This recency bias of smaller SLMs considering only the most recent data is a potential avenue for improvement.

\section{Limitations}

We highlight the limits of the scope of our study. We restrict our exploratory research to general purpose language models. Perhaps SLMs tuned for financial tasks\cite{yang_fingpt_2025,huang_open-finllms_2025} or time series foundation models\cite{rasul_lag-llama_2024,das_decoder-only_2024} can perform better at portfolio optimization. A potential avenue for future research will be to benchmark these SLMs against our SLMs and further consider if SLMs can be tuned for our specific problem of portfolio optimization. We also did not consider hybrid approaches that combine SLMs with OR methods, as done by \cite{hwang_decision-informed_2025} and \cite{lee_llm-enhanced_2025}.

Another limitation of our study is that we did not use natural language information regarding the nature of the assets being traded. In our prompts, we only name them asset 1, asset 2, etc. allowing us to see how they handle the numerical information. Perhaps adding such information can allow SLMs to use their world knowledge\cite{petroni_language_2019} to make better financial decisions, though it will be harder to avoid data contamination issues\cite{yang_rethinking_2023} as SLMs may be able to recall which stocks went up during the training period time. 

Addressing the above limitations can be a future avenue for research to help identify more niche areas where smaller SLMs can be applied for portfolio optimization. 

\section{Conclusion}
In this paper, we explore the usage of smaller SLMs for portfolio optimization. While we found promising results for cases where there are a few assets to optimize over, we find that these models (and other algorithms) struggle for cases with a larger number of assets. Addressing this scalability challenge is a promising direction that could enable broader adoption in privacy-sensitive financial domains through local model deployment.

\section*{Acknowledgment}
We used AI coding assistants (Claude Code) to implement experiments; no AI was used to generate sections of the manuscript text (formatting and minor edits only).

\bibliographystyle{IEEEtran}
\bibliography{references}

\end{document}